\documentclass[epj]{svjour}

\usepackage{amsmath,amssymb,amsfonts}
\usepackage{graphicx}
\usepackage{xcolor}
\usepackage{booktabs}
\usepackage{siunitx}
\usepackage{slashed}
\usepackage{bm}
\usepackage{adjustbox}
\usepackage{tikz}
\usetikzlibrary{arrows.meta,calc,decorations.markings}
\usepackage[colorlinks=true,linkcolor=blue!60!black,
            citecolor=blue!60!black,urlcolor=blue!60!black]{hyperref}

\newcommand{\etapm}{\eta^{\pm}}
\newcommand{\etap}{\eta^{+}}
\newcommand{\etam}{\eta^{-}}
\newcommand{\Fone}{F_{1}}
\newcommand{\Ftwo}{F_{2}}
\newcommand{\Fthree}{F_{3}}
\newcommand{\MET}{\ensuremath{\slashed{E}_{T}}}
\newcommand{\RSV}{\ensuremath{R_{\mathrm{SV}}}}
\newcommand{\mDV}{\ensuremath{m_{\mathrm{DV}}}}
\newcommand{\dT}{\ensuremath{\Delta t}}
\newcommand{\GeV}{\ensuremath{\,\mathrm{GeV}}}
\newcommand{\TeV}{\ensuremath{\,\mathrm{TeV}}}
\newcommand{\fb}{\ensuremath{\,\mathrm{fb}}}
\newcommand{\invfb}{\ensuremath{\,\mathrm{fb}^{-1}}}
\newcommand{\mm}{\ensuremath{\,\mathrm{mm}}}
\newcommand{\ps}{\ensuremath{\,\mathrm{ps}}}
\newcommand{\Deta}{\Delta_{\eta 2}}
\newcommand{\dtwoone}{\delta_{21}}
\newcommand{\sigfid}{\ensuremath{\sigma_{\mathrm{fid}}}}
\newcommand{\Nexcl}{\ensuremath{S_{95}}}
\newcommand{\etrig}{\ensuremath{\varepsilon_{\mathrm{trig}}}}

\journalname{Eur. Phys. J. C}

\begin{document}

\title{Displaced $e\mu$ Vertices and Precision Timing as a Probe of
       the Dark Linear Seesaw at the HL-LHC}
\titlerunning{Displaced $e\mu$ vertices and timing as a probe of the dark linear seesaw}

\author{Renjie Wang\thanks{\email{rjwang@ihep.ac.cn}}}
\authorrunning{R. Wang}

\institute{Institute of High Energy Physics, Chinese Academy of Sciences,
  Beijing 100049, China}

\date{\today}

\abstract{
The dark linear seesaw extends the Standard Model with a
$\mathbb{Z}_2$-odd compressed dark sector whose long-lived neutral fermion
decays through charged-lepton-flavor-violating channels, producing a
distinctive displaced $e^{\pm}\mu^{\mp}$ vertex; the same-flavor $\mu\mu$
decays also present in the benchmark are experimentally separable. We
present a feasibility study of this signature at the high-luminosity LHC,
combining a same-vertex opposite-sign $e\mu$ displaced vertex with the late
time of arrival of the slow, massive parent measured by a detector with
$\sim\!30\ps$ timing resolution. In the simulated samples the combinatorial
heavy-flavor fakes that survive the $e\mu$ requirement obey a kinematic
boundary---a high displaced-vertex mass and a large vertex radius cannot be
realized simultaneously---so a $\mDV>10\GeV$ window with $\RSV>5\mm$ places
the signal region beyond their support, with the residual reducible
background estimated from data through a timing-mirror control region. For
$m_{\etapm}=300\GeV$ and $3000\invfb$, the \textsc{Delphes}-baseline
selection yields $\simeq\!133$ signal events and a projected offline $95\%$
CL$_{s}$ upper limit on the fiducial cross section of
$\sigma\lesssim0.025\fb$, about $25$ times below the benchmark at a flat
efficiency. A factorized displaced-lepton efficiency together with the mixed
$e\mu+\mu\mu$ topology gives a nominal exclusion of ${\sim}30$ times the
benchmark for a residual background of three events and ${\sim}16$ for ten,
and ${\sim}14$ times in a pessimistic efficiency scenario. A scan of the
mass--lifetime plane reaches charged-scalar masses up to $\simeq\!450\GeV$
at the lifetime optimum. These offline fiducial sensitivities scale linearly
with an explicit event-level trigger efficiency; in the nominal scenario the
benchmark remains excluded down to a trigger efficiency of ${\simeq}3\%$.
}

\maketitle

\section{Introduction}
The origin of neutrino masses remains one of the most pressing open
questions in particle physics. Radiative and linear seesaw mechanisms
address it by generating sub-eV masses through loop or small-coupling
suppression while tying the new states to a stabilized dark
sector~\cite{Ma:2006km,Malinsky:2005bi,Akhmedov:1995ip,Akhmedov:1995vm,Cai:2017jrq}. The
dark linear seesaw (DLS)~\cite{CarcamoHernandez:2023eko,Batra:2023mds,Batra:2023bqj} realizes
this with a $\mathbb{Z}_2$-odd inert scalar doublet $\eta$ and Majorana
singlet fermions, the lightest of which closes the neutrino-mass loop
while a heavier partner $\Ftwo$ becomes long-lived. The dark Yukawa
matrix $Y_\eta$ enters the neutrino mass matrix and also governs how $\Ftwo$
decays, so the model points to a specific, correlated set of collider
observables rather than a generic missing-energy signature; the collider
observables fix only a subset of the $Y_\eta$ entries, the remaining entries
and the overall neutrino-mass scale being collider-blind.

A recent review of these constructions notes that quantitative
statements about their LHC reach require dedicated collider
simulations~\cite{Avila:2025qsc}; this is the gap the present work
fills. Existing LHC long-lived-particle searches typically exploit a
single handle---displaced jets or
vertices~\cite{CMS:2022fut,ATLAS:2023tos} or displaced
leptons~\cite{CMS:2021kdm,ATLAS:2024tnm,ATLAS:2021DisplacedLeptons}, as
surveyed in Ref.~\cite{Alimena:2019zri}. Displaced $e\mu$ vertices in
particular are not unsearched: ATLAS and CMS have looked for oppositely
charged displaced lepton pairs, including the $e\mu$
channel~\cite{ATLAS:2019tkk,CMS:2014hka,ATLAS:2026OSDileptonDV}, most
recently requiring only a single oppositely-charged displaced-lepton
vertex in $140\fb^{-1}$~\cite{ATLAS:2026OSDileptonDV}. Those analyses
target a different regime, however: they retain only vertices with
invariant mass above ${\sim}12\GeV$, rely on prompt or high-$p_T$
displaced leptons to trigger, and use no timing (Table~\ref{tab:searches}). The DLS signal sits where they lose sensitivity---a soft,
compressed production vertex with no triggerable prompt lepton and a
displaced $e\mu$ mass that peaks near $9\GeV$. A direct recast of the most
sensitive of these, the recent ATLAS opposite-sign displaced-dilepton
search~\cite{ATLAS:2026OSDileptonDV} ($140\fb^{-1}$, zero observed,
$S_{95}\!\simeq\!3$), predicts only $\simeq\!2\times10^{-3}$ signal events
in its signal region for the benchmark---about three orders of magnitude
below its sensitivity (Table~\ref{tab:atlasrecast})---driven mainly by its
hard trigger ($\mu$ with $p_T\!>\!60\GeV$ or $e$ with $p_T\!>\!140\GeV$,
against displaced leptons here with $p_T\!\lesssim\!35\GeV$); even with the
trigger removed the offline acceptance yields only one event, still below
the limit. Precision timing, in turn,
has been developed to suppress long-lived-particle
backgrounds~\cite{Liu:2018wte} and used for delayed electrons from
heavy-neutrino decays~\cite{Mason:2019okp}, but for generic long-lived
states rather than a flavor-violating displaced vertex with missing
energy. Within the scotogenic framework itself, soft displaced leptons
recoiling against missing energy~\cite{Wang:2026wid}, delayed displaced
vertices at the HL-LHC~\cite{Wang:2026miy}, ultra-compressed dark matter
tagged through four-dimensional space-and-time tracking~\cite{Wang:epjc2026},
and vector-boson-fusion timing references for four-dimensional
displaced-vertex searches~\cite{Wang:cpc2026} have each been examined as
collider probes of the dark sector. What is new here is the combination: a same-vertex CLFV $e\mu$
pair, an invisible $\Fone$ escaping the detector, and a timing delay from the
slow, massive parent, with the displaced vertex and the timing used jointly to
recover the low-mass, soft regime that the existing $e\mu$ searches
discard. We present the first dedicated feasibility study of this
combined displaced-$e\mu$-plus-timing signature and assess how
effectively it suppresses the dominant Standard-Model (SM) backgrounds
at the high-luminosity LHC (HL-LHC)~\cite{Apollinari:2017cqg}.

What makes these handles more than independent experimental tricks is a
direct consequence of two compressed mass splittings. With
$\Deta\equiv m_{\etapm}-m_{\Ftwo}=1\GeV$, the prompt lepton from
$\etapm\to\ell\Ftwo$ carries $p_{T}\sim1\GeV$ and is undetectable, so
the displaced vertex---not a prompt lepton---is the only experimental
handle on production. The separate splitting
$\dtwoone\equiv m_{\Ftwo}-m_{\Fone}=15\GeV$ fixes the energy released in
the displaced decay $\Ftwo\to\ell\ell'\Fone$, and therefore both the
kinematic endpoint of the displaced $e\mu$ invariant mass and, together
with the small Yukawa coupling, the placement of $\Ftwo$ in the
displaced regime. The displaced $e\mu$ mass window and the long lifetime
are thus controlled by the \emph{same} splitting and are not free to be
chosen independently. The remainder of this article develops the model,
the signal region, a proposed data-driven background strategy, and the
projected offline exclusion sensitivity, including a simplified-model scan of the
mass--lifetime plane; a global mapping onto the full model parameter space
is left to future work.

\section{Model and signal topology}
The DLS extends the SM by a $\mathbb{Z}_2$-odd dark sector: an inert
scalar doublet $\eta$ ($Y=1/2$), a complex gauge singlet $\xi$ ($Y=0$),
and three Majorana singlet fermions
$F_{1,2,3}$~\cite{CarcamoHernandez:2023eko,Batra:2023mds}. The
$\mathbb{Z}_2$-odd scalars $\eta$ and $\xi$ carry no vacuum expectation
value, so $\mathbb{Z}_2$ remains exact and the lightest
$\mathbb{Z}_2$-odd state is stable. The small lepton-number-violating
vacuum expectation value that seeds the linear seesaw instead resides in
the neutral component of a $\mathbb{Z}_2$-even scalar triplet $\Xi$,
$v_\Xi\simeq2\GeV$, in agreement
with the $\rho$ parameter. After electroweak symmetry breaking, and once the
$\mathbb{Z}_2$-even triplet acquires its vacuum expectation value $v_\Xi$,
the scalar spectrum contains a charged state $\etapm$ together with
neutral $CP$-even ($D_{1,2}$) and $CP$-odd ($A_{1,2}$) states, each an
$\eta$--$\xi$ mixture controlled by a small dark mixing angle
$\theta_D$; both vacuum expectation values are $\mathbb{Z}_2$-even, so the
dark $\mathbb{Z}_2$ stays exact and is never broken. Light-neutrino masses are generated radiatively through the
linear-seesaw structure: their overall scale is set by
$m_\nu\propto v_\Xi\sin2\theta_D$, so a small $\theta_D$ suppresses them,
while $Y_\eta$ enters their flavor structure. Only a subset of the $Y_\eta$
entries drives the collider phenomenology; a change of these entries can be
absorbed in the neutrino fit by the remaining, collider-blind parameters
(Sec.~\ref{sec:reach} and Appendix~\ref{app:consistency}). The
collider-relevant interactions are
\begin{equation}
  \mathcal{L}_{\mathrm{DLS}}\supset
  (Y_\eta)_{ij}\,\overline{L_i}\,\widetilde{\eta}\,F_j
  +\tfrac{1}{2}\,\overline{F_j^{\,c}}\,M_{F_j}\,F_j
  +\mathrm{h.c.},
\label{eq:lag}
\end{equation}
with $\widetilde\eta=i\sigma_2\eta^*$, lepton generation $i=e,\mu,\tau$,
and dark fermion $j=1,2,3$; the full scalar potential and neutrino-mass
terms of Ref.~\cite{CarcamoHernandez:2023eko} do not affect the signal
topology.

The benchmark fixes a compressed spectrum,
$m_{\etapm}=300\GeV$, $m_{\Ftwo}=299\GeV$, $m_{\Fone}=284\GeV$, with
$m_{\Fthree}=1\TeV$ and the neutral dark scalars at $350$--$420\GeV$, so
that $\Fone$ is the lightest $\mathbb{Z}_2$-odd state---stable on
collider scales and escaping as missing momentum---while every neutral
dark scalar lies above $\Ftwo$, and
\begin{equation}
  \Deta\equiv m_{\etapm}-m_{\Ftwo}=1\GeV,\quad
  \dtwoone\equiv m_{\Ftwo}-m_{\Fone}=15\GeV .
\label{eq:split}
\end{equation}
The Yukawa texture is hierarchical: charged-scalar pair production is a
Yukawa-independent electroweak gauge process (below), while the dominant
entry $(Y_\eta)_{\mu F_2}=0.1$ fixes the prompt $\etapm\to\mu\Ftwo$
branching fraction, the $F_1$-column couplings
$(Y_\eta)_{eF_1}=(Y_\eta)_{\mu F_1}=2.8\times10^{-4}$ control the displaced
$\Ftwo$ decay, $(Y_\eta)_{eF_2}=5\times10^{-4}$, and all remaining entries
are $\le10^{-6}$. Because every neutral dark scalar lies above $\Ftwo$, the
two-body modes $\Ftwo\to\nu\,(D_i,A_i)$ are kinematically closed for any
value of $\theta_D$, so each $\Ftwo$ decays only through three-body channels.
The dominant ones are the charged-current displaced modes below; the
neutral-current three-body mode $\Ftwo\to\Fone\nu\bar\nu$, mediated by the
same off-shell neutral scalars $(D_i,A_i)$ through the $\overline{\nu}\eta^0F$
coupling, is open but subdominant. Computed with \textsc{MadWidth} over the
full phase space it carries a branching fraction of $1.2\%$ for the benchmark
(Table~\ref{tab:f2br}): the neutral mediators are heavier than $\etapm$ and
sit further from the kinematic edge, suppressing the neutral propagator, while
the lepton-number-violating part $\Ftwo\to\Fone\nu\nu$ is additionally
suppressed by the $CP$-even/$CP$-odd near-degeneracy that also protects the
light-neutrino mass ($m_\nu\propto m_{D}^2-m_{A}^2$), leaving the
lepton-number-conserving $\nu\bar\nu$ mode to set the small invisible rate.
The invisible branching is nearly independent of $\theta_D$ over the viable
range, and $\theta_D$ is correspondingly left small, as required by the
neutrino-mass relation $m_\nu\propto\sin2\theta_D$.

Charged scalars are pair-produced through Drell--Yan $\gamma^*/Z^*$
exchange, a Yukawa-independent process with
$\sigma(pp\to\etap\etam)\approx3.4\fb$ at $m_{\etapm}=300\GeV$, well above
the LEP kinematic reach for pair-produced charged states. (LEP
slepton and inert-doublet searches constrain charged scalars only below
${\sim}100\GeV$, with a bound that depends on the mass splitting and decay
topology; the compressed-spectrum chargino analysis of
Ref.~\cite{ALEPH:2002gap}, which uses an initial-state-radiation tag to
reach near-degenerate states down to ${\simeq}88\GeV$, illustrates the
relevant search strategy but applies to a fermion and does not directly
bound $\etapm$.) Each $\etapm$
decays promptly ($c\tau\sim0.1\,\mathrm{nm}$) to a soft, undetected
lepton and a $\Ftwo$; with $\Deta=1\GeV$ this lepton carries
$p_T\sim1\GeV$ and is invisible, so the displaced vertex is the only
handle on production. The long-lived $\Ftwo$ then decays through an
off-shell $\etapm$,
\begin{equation}
  \Ftwo\xrightarrow{\;\etapm{}^*\;}\ell_a^{\pm}\ell_b^{\mp}\,\Fone,
  \qquad
  \mathcal{M}\propto
  \frac{(Y_\eta)_{aF_2}(Y_\eta)_{bF_1}}{q^2-m_{\etapm}^2},
\label{eq:amp}
\end{equation}
so that production and decay sample \emph{different} columns of $Y_\eta$,
and the $e^{\pm}\mu^{\mp}$ pair is intrinsically flavor-violating. The
small $F_1$-column couplings suppress the rate---the width follows the
three-body off-shell scaling
$\Gamma(\Ftwo)\propto|(Y_\eta)_{\mu F_2}(Y_\eta)_{\ell F_1}|^2\,\dtwoone^{5}/m_{\etapm}^{4}$, with the exact
expression in Ref.~\cite{CarcamoHernandez:2023eko}---giving a proper decay
length $c\tau(\Ftwo)=68.8\mm$ (including the small invisible mode in the total
width), squarely inside the tracker. Because the
energy release is fixed by $\dtwoone=15\GeV$, the displaced $e\mu$
invariant mass has a kinematic endpoint at $15\GeV$ and peaks near
$9\GeV$.

\begin{figure}[t]
\centering
\begin{tikzpicture}[scale=0.85,>=Latex,
  fer/.style={postaction=decorate,
    decoration={markings,mark=at position 0.55 with {\arrow{Latex}}}}]
  \coordinate (IP)  at (0,0);
  \coordinate (DTa) at (2.4, 1.25);
  \coordinate (DVa) at (5.1, 1.25);
  \coordinate (DTb) at (2.4,-1.25);
  \coordinate (DVb) at (5.1,-1.25);
  \draw[fer,thick] (-1.5, 0.16) node[left,font=\small]{$p$} -- (IP);
  \draw[fer,thick] (-1.5,-0.16) node[left,font=\small]{$p$} -- (IP);
  \filldraw[fill=gray!18,draw=black] (IP) circle (0.20cm);
  \node[font=\scriptsize,gray,above=2pt] at (IP) {$\gamma^*/Z^*$};
  \draw[red!70!black,dashed,thick,fer] (IP)--node[above,sloped,font=\small]{$\etap$}(DTa);
  \draw[red!70!black,dashed,thick,fer] (IP)--node[below,sloped,font=\small]{$\etam$}(DTb);
  \draw[gray!65,fer] (DTa)--node[above right,font=\scriptsize,gray]{$\ell$ (soft)}++(150:1.5);
  \draw[gray!65,fer] (DTb)--node[below right,font=\scriptsize,gray]{$\ell$ (soft)}++(-150:1.5);
  \filldraw[red!70!black] (DTa) circle (2pt);
  \filldraw[red!70!black] (DTb) circle (2pt);
  \draw[blue!70!black,thick,fer] (DTa)--node[below=1pt,font=\scriptsize]{$\Ftwo\;(c\tau\!\simeq\!70\mm)$}(DVa);
  \draw[blue!70!black,thick,fer] (DTb)--node[above=1pt,font=\scriptsize]{$\Ftwo$}(DVb);
  \filldraw[blue!70!black] (DVa) circle (2pt);
  \filldraw[blue!70!black] (DVb) circle (2pt);
  \draw[blue!70!black,fer] (DVa)--node[above,sloped,font=\scriptsize]{$e^{\pm}$}++(40:1.5);
  \draw[blue!70!black,fer] (DVa)--node[below,sloped,font=\scriptsize]{$\mu^{\mp}$}++(5:1.5);
  \draw[gray!55,densely dotted,->] (DVa)--node[above,sloped,font=\scriptsize,gray]{$\Fone\,(\MET)$}++(75:1.4);
  \draw[blue!70!black,fer] (DVb)--node[below,sloped,font=\scriptsize]{$e^{\pm}$}++(-40:1.5);
  \draw[blue!70!black,fer] (DVb)--node[above,sloped,font=\scriptsize]{$\mu^{\mp}$}++(-5:1.5);
  \draw[gray!55,densely dotted,->] (DVb)--node[below,sloped,font=\scriptsize,gray]{$\Fone\,(\MET)$}++(-75:1.4);
  \node[font=\scriptsize,teal!70!black] at (5.1,0.05){$\dtwoone\!=\!15\GeV$};
\end{tikzpicture}
\caption{Signal topology. Drell--Yan production of $\etap\etam$ at the
interaction point; each $\etapm$ decays promptly to an undetectable soft
lepton ($\Deta=1\GeV$) and a long-lived $\Ftwo$. Each $\Ftwo$ travels
$\mathcal{O}(10$--$100)\mm$ before decaying to a displaced
$e^{\pm}\mu^{\mp}$ pair and an invisible $\Fone$; $\dtwoone=15\GeV$ sets
the displaced $e\mu$ mass endpoint, and the slow $\Ftwo$ imprints a late
time of arrival on the displaced leptons.}
\label{fig:topo}
\end{figure}
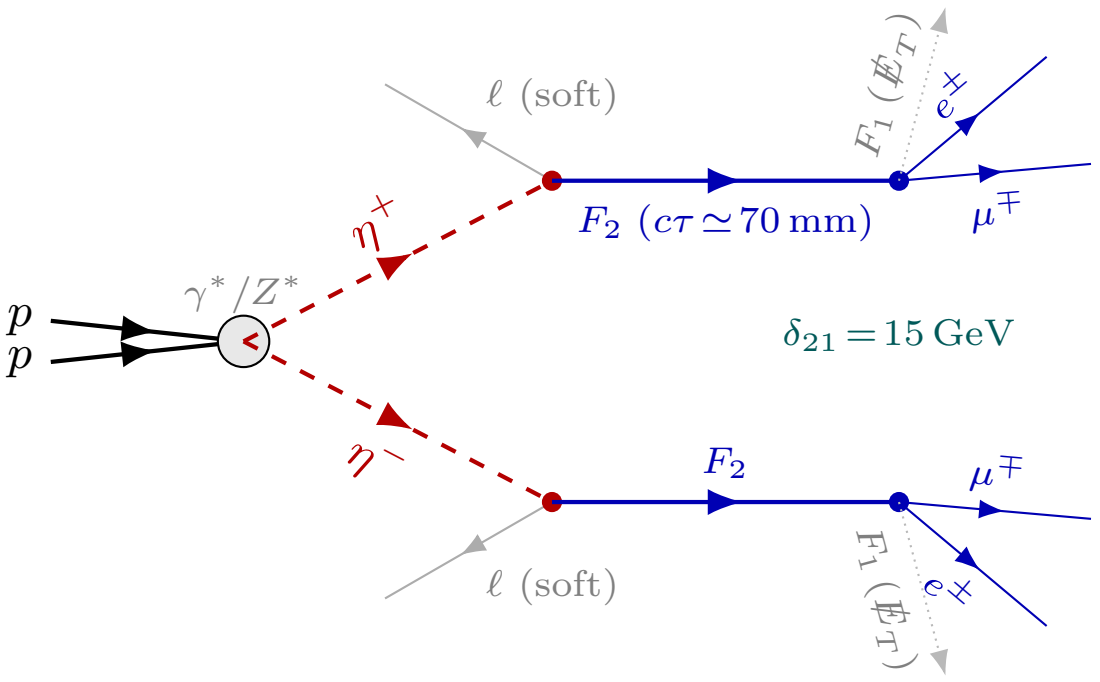

The resulting topology, Fig.~\ref{fig:topo}, carries two correlated
experimental handles---a same-vertex displaced $e^{\pm}\mu^{\mp}$ pair
and a late time of arrival of the displaced leptons reflecting the slow,
massive $\Ftwo$---together with the two invisible $\Fone$ that escape as
moderate missing momentum (median $\MET\!\simeq\!84\GeV$), which we do not
impose as an explicit selection. No SM process
generates a displaced $e^{\pm}\mu^{\mp}$ vertex together with
displaced leptons arriving late from a slow massive parent in a single hard scatter, which is the
physical basis for the data-driven background estimate below.

\section{Simulation}
\label{sec:sim}
Signal events are generated by
\textsc{MadGraph5\_aMC@NLO}~\cite{Alwall:2014hca} at leading order from a
FeynRules~\cite{Alloul:2013bka} implementation of the model, with
NNPDF2.3~LO parton distributions~\cite{Ball:2012cx} at
$\sqrt{s}=14\TeV$. The full process is generated as the forced decay
chain
\begin{equation}
  pp\to\etap\etam,\qquad
  \etapm\to\mu^{\pm}\Ftwo,\qquad
  \Ftwo\to e^{\pm}\mu^{\mp}\Fone,
\label{eq:proc}
\end{equation}
so that the matrix element describes the configuration in which both
$\Ftwo$ decay to $e\mu$. Because $\Ftwo$ is a Majorana fermion, each
vertex decays to $\mu^{+}e^{-}\Fone$ or $\mu^{-}e^{+}\Fone$ with equal
rate, and the detector reconstructs an opposite-sign $e\mu$ vertex in
either case; the two independent vertices therefore realize four
equivalent charge orderings, all with identical kinematics, which are
summed, giving a cross section into the both-$e\mu$ final state of
$\sigfid=0.604\fb$.

For the benchmark texture the three-body width is shared between two
comparable modes, $\Ftwo\to e^{\pm}\mu^{\mp}\Fone$ and
$\Ftwo\to\mu^{+}\mu^{-}\Fone$ (Table~\ref{tab:f2br}), the $ee$ and
$\tau$ modes being negligible. The offline selection requires only one
same-vertex $e\mu$ pair (below), so events in which one $\Ftwo$ yields an
$e\mu$ vertex while the other decays to $\mu\mu$ also pass. We take
$\sigfid=0.604\fb$, the cross section into the both-$e\mu$ configuration of
Eq.~(\ref{eq:proc}), as the \emph{normalization} against which the fiducial
limit is quoted; the same-flavor mode enters this normalization only through
the total width in the denominator of $\mathrm{Br}(\Ftwo\to e\mu)$. The mixed
$e\mu+\mu\mu$ topology carries genuine signal acceptance and is \emph{not}
discarded: rather than fold it into $\sigfid$, we add it directly at the event
level through the factorized per-vertex efficiency (Sec.~\ref{sec:selection},
Table~\ref{tab:trackeff}), where it contributes $58\%$ of the tagged signal
and drives the nominal yield above the both-$e\mu$ baseline. Normalising the
limit to the both-$e\mu$ $\sigfid$ while accounting for the mixed topology in
the event-level efficiency is therefore a conservative choice for the
cross-section normalization. Including the invisible mode of
Table~\ref{tab:f2br} reduces $\mathrm{Br}(\Ftwo\to e\mu)$ from $0.427$ to $0.421$ and hence
the both-$e\mu$ $\sigfid\propto\mathrm{Br}(\Ftwo\to e\mu)^2$ by $\simeq3\%$, to
$0.587\fb$. This does not affect the reported limit
$\sigfid^{95}\simeq0.025\fb$ [Eq.~(\ref{eq:siglim})], a limit on the fiducial
cross section itself that is independent of the model normalization. The
normalization enters only the yields and exclusion factors: the nominal and
pessimistic yields (Table~\ref{tab:trackeff}) use the updated branching
fraction, while the flat baseline is quoted with $0.604\fb$; the updated value
would lower it from $133$ to $129$ events ($24.6\times\to23.9\times$), well
below the spread between the efficiency scenarios.
The signal yield is
\begin{equation}
  S=\sigfid\,\mathcal{L}\,\varepsilon\,\etrig ,
\label{eq:Ns}
\end{equation}
where $\varepsilon$ is the offline selection efficiency and $\etrig$ the
event-level trigger efficiency. Since the L1/HLT displaced-track trigger is
not simulated (Sec.~\ref{sec:selection}), no value is assigned to $\etrig$:
all yields, limits, and contours in this paper are \emph{offline fiducial}
sensitivities quoted at $\etrig=1$, and their dependence on $\etrig$ is given
in Sec.~\ref{sec:results} (Table~\ref{tab:trig}).

\begin{table}[t]
\centering
\caption{Three-body decay modes of $\Ftwo$ for the benchmark Yukawa
texture, with the leading coupling product controlling each mode. Branching
fractions are computed with \textsc{MadWidth}~\cite{Alwall:2014hca} over the
full three-body phase space and normalised to the \emph{total} width, so the
invisible mode is included. The $e\mu$ and $\mu\mu$ charged modes dominate;
the neutral-current invisible mode $\Ftwo\to\Fone\nu\bar\nu$ carries only
$1.2\%$ (see text and Appendix~\ref{app:width}), and the $ee$ and $\tau$
modes are negligible. Since the selection requires at least one same-vertex
$e\mu$ pair, the mixed $e\mu+\mu\mu$ topology also contributes, making the
yield based on the both-$e\mu$ rate alone conservative.}
\label{tab:f2br}
\begin{tabular}{lcc}
\toprule
mode & leading coupling product & Br \\
\midrule
$\Ftwo\to e^{\pm}\mu^{\mp}\Fone$ & $(Y_\eta)_{\mu F_2}(Y_\eta)_{eF_1}$ & $0.42$ \\
$\Ftwo\to \mu^{+}\mu^{-}\Fone$   & $(Y_\eta)_{\mu F_2}(Y_\eta)_{\mu F_1}$ & $0.57$ \\
$\Ftwo\to \Fone\,\nu\bar\nu$     & $(Y_\eta)_{\mu F_2}(Y_\eta)_{\ell F_1}$ & $0.012$ \\
$\Ftwo\to e^{+}e^{-}\Fone$       & $(Y_\eta)_{eF_2}(Y_\eta)_{eF_1}$ & $\lesssim10^{-5}$ \\
$\Ftwo\to \tau\,\ell\,\Fone$     & $\propto(Y_\eta)_{\tau j}$           & negligible \\
\bottomrule
\end{tabular}
\end{table}

The events are showered and decayed with
\textsc{Pythia~8}~\cite{Bierlich:2022pfr}. The proper lifetime of $\Ftwo$
is set in the generator through its particle-data entry,
\texttt{9000011:all = F2 F2 2 0 0 $m_{F_2}$ 0 0 0 X}, read from a command file
for each point of the scan, whose last field \texttt{X} is $\tau_0$ in
$\mathrm{mm}/c$, i.e.\ $c\tau$ in millimetres (with
\texttt{9000011:mayDecay\,=\,false}, the decay being taken from the event
record). With \texttt{LesHouches:setLifetime\,=\,2} \textsc{Pythia} generates
the lifetimes of the particles in the Les Houches record from this $\tau_0$,
so that the displaced decay vertex---its spatial position \emph{and} the
arrival time of the daughters---is produced from the physical lifetime rather
than from the zero-displacement vertex of the matrix element. The benchmark
sample uses $\texttt{X}=69.6$, the value before the invisible mode was added
to the width, which changes the selected yield by less than $0.5\%$ with
respect to $c\tau=68.8\mm$. The late arrival on which
the timing selection rests then follows directly from the slow, massive
$\Ftwo$. The lifetime is the only quantity scanned: because the
production kinematics and $\sigfid$ are independent of $c\tau$, the
matrix-element generation is performed once per mass and reused across the
lifetime grid. Here $c\tau$ is treated as a phenomenological free parameter
(a simplified-model scan; see Sec.~\ref{sec:reach} for the mapping to the
underlying couplings). A hadron-level displaced-lepton filter (each lepton
$p_T>4\GeV$, $|\eta|<2.6$, production radius $>1\mm$, at least one $e$ and
one $\mu$) is applied strictly looser than the offline selection, so it
cannot remove an event that would pass the analysis; the benchmark
efficiency is quoted relative to all generated events.

Detector response is modeled with
\textsc{Delphes~3}~\cite{deFavereau:2013fsa} in the CMS Phase-2
configuration at $\langle\mu\rangle=200$ pileup, augmented with a timing
module that smears hit times to $\sigma_t=30\ps$ as specified for the CMS
MIP timing detector~\cite{CMS:2667167}; the ATLAS HGTD~\cite{ATLAS:HGTD_TDR}
reaches a comparable resolution, so the results are not specific to one
experiment. The use of precision timing to suppress long-lived-particle
backgrounds follows Ref.~\cite{Liu:2018wte}.

\begin{table}[t]
\centering
\caption{Benchmark reach under the factorized displaced-lepton efficiency
and the event-level mixed-topology treatment. The \textsc{Delphes} baseline
is the both-$e\mu$ yield with a flat, kinematics-independent efficiency
($w=1$, $S_0\simeq133$ for $\sigfid=0.604\fb$). The nominal and pessimistic rows apply
the factorized per-lepton efficiency $\varepsilon_e\varepsilon_\mu$
(mean per-vertex weight $\langle w\rangle$, evaluated on the $|d_0|$,
$R_{\rm SV}$, $p_T$, $\eta$ of each displaced lepton) and build the yield at
event level [Eq.~(\ref{eq:psr})] including the mixed $e\mu+\mu\mu$ topology,
with the updated $\mathrm{Br}(\Ftwo\to e\mu)$ of Sec.~\ref{sec:sim}. The last two columns give the exclusion factor $\sigfid/\sigfid^{95}$ at the
nominal ($B=3$) and conservative ($B=10$) backgrounds of
Table~\ref{tab:bkgscen}. Because the mixed topology (which contributes $58\%$
of the tagged signal) was previously neglected, the nominal yield exceeds the
flat-efficiency baseline despite $\langle w\rangle<1$. All entries are at
$\etrig=1$.}
\begin{adjustbox}{max width=\columnwidth}
\label{tab:trackeff}
\begin{tabular}{lccccc}
\toprule
scenario & $\langle w\rangle$ & topology & $S$ & excl.\ ($B{=}3$) & excl.\ ($B{=}10$) \\
\midrule
\textsc{Delphes} baseline & $1.00$ & both-$e\mu$ & $133$ & $25\times$ & $13\times$ \\
nominal      & $0.52$ & $+\,$mixed & $164$ & $30\times$ & $16\times$ \\
pessimistic  & $0.25$ & $+\,$mixed & $78$  & $14\times$ & $7.8\times$ \\
\bottomrule
\end{tabular}
\end{adjustbox}
\end{table}

\section{Event selection and signal region}
\label{sec:selection}
Because the prompt lepton from $\etapm\to\mu\Ftwo$ is far too soft
($p_T\sim1\GeV$) for the standard isolated-lepton thresholds, event
retention must come from the displaced decay products themselves. We
therefore quote the main sensitivity as an \emph{offline fiducial} reach
and treat the trigger as the separate event-level factor $\etrig$ of
Eq.~(\ref{eq:Ns}) rather than a simulated selection. The assumed path is the HL-LHC L1 track
trigger~\cite{CMS:Phase2L1TriggerTDR} seeding an HLT displaced-dilepton
vertex reconstruction: two moderate-impact-parameter displaced tracks
forming a low-mass ($\mDV\!\sim\!10$--$16\GeV$) displaced vertex provide
the primary L1 seed, with an ISR-jet-plus-$\MET$ seed as a backup for
events whose displaced tracks fall outside the L1 displaced-track $|d_0|$
acceptance. At HLT the $e\mu$ vertex is built from a large-radius-tracking
electron leg matched to an ECAL cluster and a standalone/global displaced
muon leg, across the signal-region radius range $\RSV\simeq26$--$79\mm$.
This implementation is not simulated here: \textsc{Delphes} supplies the
prompt $(p_T,\eta)$ lepton efficiency but neither the L1/HLT
displaced-track acceptance over this radius nor the offline large-radius
tracking efficiency for leptons produced at
$L_{xy}\!\sim\!\mathcal{O}(10$--$100)\mm$, which is the leading
reconstruction systematic. Rather than absorb this into a single flat
factor, we apply a \emph{factorized} per-displaced-lepton efficiency
$\varepsilon_{\rm lep}=\varepsilon_0^{\rm flavor}\,f_{d_0}(|d_0|)\,
f_{\rm vtx}(R_{\rm SV})\,f_{p_T}(p_T)\,f_\eta(\eta)$, evaluated on each
lepton's kinematics and anchored to ATLAS large-radius-tracking and CMS
displaced-lepton performance~\cite{ATLAS:2021DisplacedLeptons,Alimena:2019zri};
the $e\mu$-vertex weight is $w=\varepsilon_e\varepsilon_\mu$. Two scenarios,
\emph{nominal} (tuned to Run-3 large-radius tracking) and \emph{pessimistic}
(a conservative down-variation), bracket the result; both describe offline
reconstruction only, the trigger entering through $\etrig$. The yield is then
built event by event: because each event contains two independent $F_2$
decays, the signal region (at least one reconstructed $e\mu$ vertex) collects
both the both-$e\mu$ topology (with two taggable vertices) and the mixed
$e\mu+\mu\mu$ topology, the latter previously neglected. Each reconstructed
$e\mu$ vertex is matched to the $\Ftwo$ decay it originates from, and the two
decays receive their own tagging probabilities $A_k=\Theta_k w_k$ ($k=1,2$),
where $\Theta_k\in\{0,1\}$ records whether vertex $k$ passes the requirements
below, with its own arrival time, and $w_k$ is evaluated on its own leptons.
With $b\equiv\mathrm{Br}(\Ftwo\to e\mu\Fone)$ the event enters the signal
region with probability
\begin{equation}
  P_{\rm SR}=b^{2}\bigl[1-(1-A_1)(1-A_2)\bigr]+b\,(1-b)\,(A_1+A_2),
\label{eq:psr}
\end{equation}
summed over the simulated events with $A_1$ and $A_2$ entering individually;
the second term, in which the other $\Ftwo$ decays to $\mu\mu$ or invisibly,
is built from the simulated $e\mu$ vertices since the two decays are
independent. The yield is $S=\sigma(pp\to\etap\etam)\,\mathrm{Br}(\etapm\to\mu^\pm\Ftwo)^2\,\mathcal{L}\,\etrig\,\langle P_{\rm SR}\rangle$,
with $\langle P_{\rm SR}\rangle$ the average over the generated events, so that for
$w_k=1$ the both-$e\mu$ term reproduces Eq.~(\ref{eq:Ns}). This replaces the flat $\varepsilon_\ell^2$ scaling by a direct,
kinematics-dependent event-level efficiency (Table~\ref{tab:trackeff}). The
mean per-vertex weight is $\langle w\rangle\simeq0.52$ (nominal) and $0.25$
(pessimistic), close to and about half of the previously assumed
$\varepsilon_\ell^2=0.56$, respectively; the mixed topology contributes
$58\%$ of the tagged signal, whereas both vertices pass in only $2\%$ of the
selected events. The net nominal yield is therefore $\simeq1.24$ times the
flat-efficiency baseline, and the benchmark exclusion is $\sim\!30\times$ for
$B=3$ and $\sim\!16\times$ at the conservative $B=10$, and $\sim\!14\times$ in
the pessimistic scenario (Table~\ref{tab:trackeff}). The \textsc{Delphes} baseline
$w=1$ is a flat-efficiency reference, not the nominal result.
Displaced tracks are clustered into candidate vertices; a vertex is
tagged when it contains an opposite-sign $e^{\pm}\mu^{\mp}$ pair
sharing a common displaced origin (transverse impact parameter
$>3\mm$), and an event is selected if it contains at least one such
tagged vertex. Three further requirements define the signal region, each
motivated by a distinct discriminant.

\begin{figure}[t]
\centering
\includegraphics[width=0.9\columnwidth]{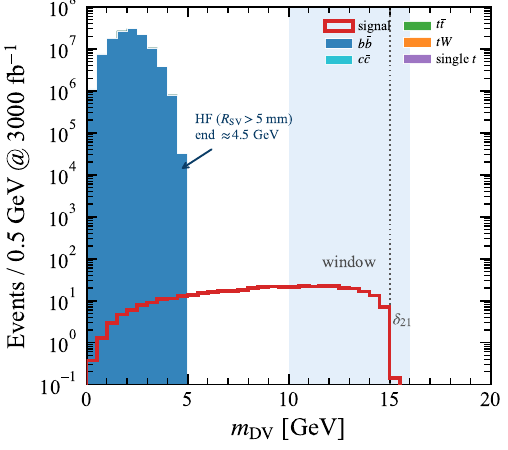}
\caption{Displaced $e\mu$ vertex invariant mass after the displaced
requirement $\RSV>5\mm$, for signal ($m_{\etapm}=300\GeV$,
$c\tau\!\simeq\!70\mm$) and the five simulated backgrounds, weighted to
$3000\invfb$. The signal rises to its endpoint at $\dtwoone=15\GeV$; the
shaded band is the $10<\mDV<16\GeV$ window. Once the displaced requirement
is imposed every heavy-flavor background terminates near $4.5\GeV$---in
the simulated samples no combinatorial fake reaches both a large vertex
radius and a high mass---so the window contains no simulated heavy-flavor
candidate; a real analysis would confirm this with high-statistics
sidebands and detector material maps.}
\label{fig:mdv}
\end{figure}

A displaced-vertex mass window $10<\mDV<16\GeV$ selects the
flavor-violating decay (Fig.~\ref{fig:mdv}): the $e\mu$ invariant mass
from $\Ftwo\to e\mu\Fone$ rises to its endpoint at $\dtwoone=15\GeV$ and
peaks near $9\GeV$. The lower edge is placed well above the
heavy-flavor regime: the combinatorial fakes that survive $\RSV>5\mm$
have a mass spectrum that terminates near $4.5\GeV$, set by the $b$-hadron
mass scale, because a high $e\mu$ mass at a large vertex radius is
kinematically inaccessible to a single displaced cascade (the high-mass
fakes instead arise from track pairs in the jet core, at small $\RSV$).
The window therefore lies beyond the support of the simulated background,
at the cost of $\sim\!40\%$ of the signal relative to a $6\GeV$ edge---a
trade that exchanges a small loss in yield for a region free of simulated
reducible background.
A secondary-vertex radius cut $\RSV>5\mm$ is the
dominant discriminant: genuine $\Ftwo$ decays occur
at $\RSV\sim40\mm$, whereas the only surviving SM fakes are combinatorial
vertices embedded in jets at $\RSV\sim3$--$4\mm$. Finally, the displaced
leptons must arrive late: the median time delay relative to a prompt
($\beta=1$) reference satisfies
\begin{equation}
  \dT_{\mathrm{med}}>+90\ps\;\;(=3\sigma_t),
\label{eq:timing}
\end{equation}
a delay produced by the slow $\Ftwo$ time of flight. The mirror
requirement $\dT_{\mathrm{med}}<-90\ps$ defines a kinematically identical
control region (CR). Genuine signal enters it only through mis-associated
primary-vertex times, at ${\simeq}10\%$ of the signal-region yield for the
benchmark, which is carried in the likelihood (Appendix~\ref{app:ddbkg}); the CR is otherwise filled by mismeasured and
wrong-primary-vertex times, providing a data-driven background estimate.

\section{Backgrounds}
Two background classes can fake the signature: genuine heavy-flavor
$e\mu$ vertices from $b\to c\to\ell$ cascades, and instrumental fakes
(photon conversions, hadronic interactions in material, $V^0$ decays, and
$\pi/K$ decay-in-flight) that are absent from the fast simulation
altogether. Neither can be taken from Monte Carlo at face value, so the
background is estimated from data, with simulation used only as a
cross-check where it is statistically adequate.

The instrumental fakes are controlled by the same requirements that define
the signature, as established by displaced-vertex searches at the LHC.
Photon conversions yield an $e^+e^-$ pair of near-zero invariant mass and
are eliminated both by the different-flavor $e\mu$ requirement and by the
$\mDV>10\GeV$ window. Long-lived SM hadrons ($K^0_S$, $\Lambda$) and
$\pi/K$ decays in flight give hadronic or single-lepton final states with
masses below ${\sim}1\GeV$, well outside the mass window and without a
genuine $e\mu$ pair. Hadronic interactions in detector material---the
dominant instrumental background in displaced-vertex searches---are
localized at the material radii and produce collimated, low-mass vertices;
they are removed by material-map vetoes and, for the surviving tail, by the
$\mDV>10\GeV$ requirement~\cite{Alimena:2019zri}. The most closely
analogous measurements, ATLAS displaced dilepton-vertex searches, reduce
these instrumental fakes to a negligible level using a comparable
displaced-mass selection together with a data-driven
estimate~\cite{ATLAS:2026OSDileptonDV,ATLAS:2019tkk}; our additional
different-flavor $e\mu$ and precision-timing requirements only strengthen
the rejection. We therefore expect the instrumental contribution to lie
well below the heavy-flavor benchmark, treat the heavy-flavor combinatorial
fakes as the only quantitatively relevant background, and---because even
this component cannot be counted reliably in simulation---report the
sensitivity as a function of the residual background $B$ as the primary
result, with $B\simeq3$ serving only to anchor the discussion.

\begin{figure}[t]
\centering
\includegraphics[width=0.9\columnwidth]{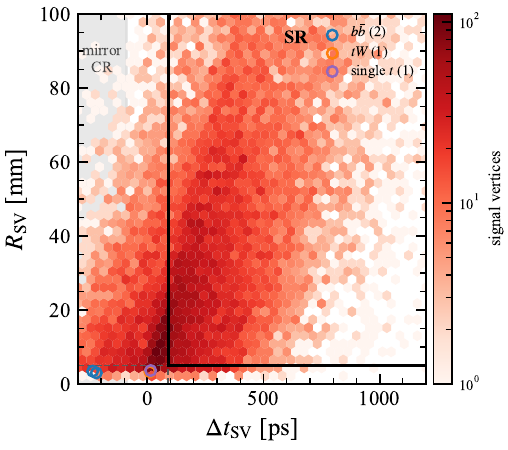}
\caption{Secondary-vertex radius $\RSV$ versus time delay
$\Delta t_{\rm SV}$ for events passing the $e\mu$ and $10<\mDV<16\GeV$
requirements. Signal ($m_{\etapm}=300\GeV$, red density) populates large
$\RSV$ and positive $\Delta t_{\rm SV}$; the simulated background
survivors (open markers, counts in parentheses, each carrying a weight up
to $3\times10^{4}$) sit at $\RSV\lesssim4\mm$. The
signal region ($\RSV>5\mm$, $\Delta t_{\rm SV}>+90\ps$; solid box)
contains no simulated background; the shaded band is the timing-mirror
control region $\Delta t_{\rm SV}<-90\ps$.}
\label{fig:money}
\end{figure}

Five heavy-flavor processes are simulated through the full chain
($b\bar b$ and $c\bar c$ at $\sigma\approx3.1$ and
$2.1\times10^{6}\,\mathrm{pb}$; $t\bar t$ $598$, $tW$ $66$, single top
$204\,\mathrm{pb}$). After the $e\mu$ and mass requirements the only
candidates are combinatorial fakes---two in $b\bar b$, one in $tW$, one in
single top---all at $\RSV\sim3$--$4\mm$, and \emph{none} survives
$\RSV>5\mm$ (Fig.~\ref{fig:money}). The simulation cannot, however,
establish a small background by direct counting: with the $b\bar b$
sample carrying a weight of $\sim\!3\times10^{4}$ events per generated
candidate, an empty signal region only bounds the yield at
$\mathcal{O}(10^{4})$, and we do not infer the residual background from
direct Monte Carlo counting. What the simulation does is motivate the
sideband structure: across the full
$b\bar b$ sample the displaced ($\RSV>5\mm$) fakes never exceed
$\mDV\simeq4.5\GeV$, so an extrapolation of their steeply falling mass
spectrum into the $10$--$16\GeV$ window motivates a benchmark residual of
$B\simeq3$ events, conservative in that it ignores the physical $b$-hadron
mass cutoff. This value is therefore not a counted background but a
benchmark for a future data-driven measurement; we quote the sensitivity
as a function of $B$ throughout (Fig.~\ref{fig:reachB}). In a real
analysis the residual would be set from data through the timing
mirror of Eq.~\eqref{eq:timing}, with the measured signal contamination of
the early-time region carried in the likelihood (Appendix~\ref{app:ddbkg}): the
signal-region yield is predicted as $N_{\rm SR}=\kappa\,N_{\rm mirror}$,
where the late/early transfer factor $\kappa$ is \emph{measured} in a
prompt control sample. We find that displaced fakes are not perfectly
time-symmetric---$\kappa$ rises from $\simeq\!1.0$ at $\RSV\sim3$--$5\mm$
to $\simeq\!1.5$--$2$ at large radius, an effect of the upstream
primary-vertex time reference---so $\kappa$ is taken as a function of
$\RSV$ rather than fixed to unity, and its uncertainty is propagated into
the likelihood. A same-sign $e^{\pm}\mu^{\pm}$ selection, low-mass
($\mDV<5\GeV$) and low-radius ($\RSV<5\mm$) sidebands, and an ABCD
construction in $(\mDV,\dT)$ together provide a multi-region closure that
would validate the estimate on data.

The value $B\simeq3$ is thus a benchmark, not a result: the $b\bar b$ and
$c\bar c$ samples are statistics-limited (equivalent luminosities $0.09$
and $0.47\invfb$, far below the $3000\invfb$ target), so the projection
rests on the $\mDV$--$\RSV$ kinematic boundary and on the proposed
data-driven control region rather than on a counted yield. As shown below,
the exclusion is insensitive to the precise value of $B$ over the full
plausible range.

\section{Results}
\label{sec:results}
Table~\ref{tab:cutflow} gives the signal cut flow. As anticipated from
the topology, the efficiency is dominated by the requirement that both
displaced leptons reconstruct as an $e\mu$ pair at a common vertex, which
removes more than half of the geometrically reconstructed vertices, and
by the late-timing requirement, which retains the $69\%$ of decays whose
$\Ftwo$ is slow enough to delay the leptons beyond $+90\ps$. After the
$10<\mDV<16\GeV$ window and $\RSV>5\mm$, the selection efficiency is
$\varepsilon=0.0733$, giving, from Eq.~\eqref{eq:Ns},
\begin{equation}
  S=0.604\fb\times3000\invfb\times0.0733\simeq133\;\text{events}.
\end{equation}

\begin{table}[t]
\centering
\caption{Signal cut flow at $m_{\etapm}=300\GeV$, $c\tau(\Ftwo)\simeq70\mm$,
quoted as cumulative efficiencies relative to all generated events. The
first row is the hadron-level displaced-lepton filter together with the
truth-fiducial requirement (looser than the offline selection); the final
efficiency $\varepsilon=0.0733$ adds the $10<\mDV<16\GeV$ window and the
$\RSV>5\mm$ requirement on top of the timing selection.}
\label{tab:cutflow}
\begin{tabular}{lc}
\toprule
Selection stage & Efficiency \\
\midrule
Generator filter $+$ fiducial    & $0.758$ \\
Displaced-track vertex clustered & $0.605$ \\
Geometric vertex                 & $0.549$ \\
Lepton-tagged vertex             & $0.492$ \\
Same-vertex $e\mu$ pair          & $0.248$ \\
Late timing ($\dT_{\mathrm{med}}>+90\ps$) & $0.170$ \\
$\mDV$ window $+$ $\RSV>5\mm$     & $\mathbf{0.0733}$ \\
\bottomrule
\end{tabular}
\end{table}

\begin{figure}[t]
\centering
\includegraphics[width=0.9\columnwidth]{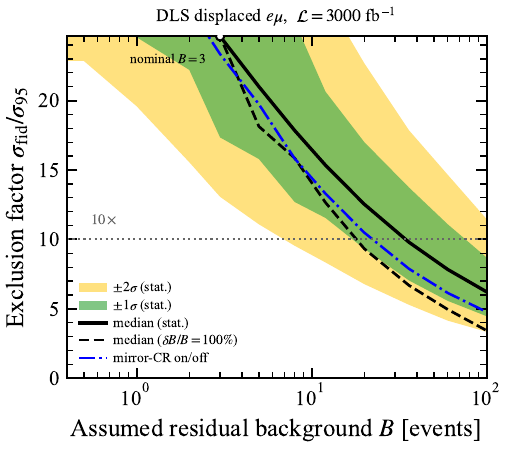}
\caption{Median exclusion factor $\sigfid/\sigfid^{95}$ at the
$m_{\etapm}=300\GeV$ benchmark versus the assumed residual background
$B$. Green and yellow bands are the $\pm1\sigma$ and $\pm2\sigma$
statistical expectations for a known background; the dashed curve adds a
$100\%$ normalization uncertainty and the blue dash-dotted curve is the
mirror-control-region (on/off) treatment including the control-region
statistics (shown without the ${\simeq}10\%$ signal contamination of the
control region, which raises the on/off $\Nexcl$ by $5\%$ at $B=3$ and $11\%$ at $B=10$;
Appendix~\ref{app:ddbkg}). The exclusion stays above the ten-fold level (dotted) for any
$B\lesssim10$. The benchmark residual, motivated by the mass/radius
sidebands and to be measured from data, is $B\simeq3$.}
\label{fig:reachB}
\end{figure}

The expected $95\%$~CL upper limit is obtained from the CL$_s$
criterion~\cite{Read:2002hq}, evaluated with the \emph{exact} Poisson
likelihood appropriate to the low signal-region counts here rather than
with the asymptotic profile-likelihood formulae~\cite{Cowan:2010js}. The
signal region is a single Poisson bin of mean $S+B$, with the residual
background $B$ treated as a parameter whose normalization uncertainty
$\delta B/B$ enters as a nuisance parameter; constraining $B$ instead with
the timing-mirror control region, folded in as an on/off (Poisson, i.e.\
gamma-distributed) auxiliary measurement, is discussed below. Taking $n_{\rm obs}=B$ for the expected (median) limit,
\begin{equation}
  \mathrm{CL}_s\equiv\frac{P(n\le n_{\rm obs}\mid S+B)}{P(n\le n_{\rm obs}\mid B)}<0.05 ,
\label{eq:cls}
\end{equation}
the benchmark residual $B\simeq3$ gives $\Nexcl\simeq5.4$ and, at
$\etrig=1$, a limit on the fiducial cross section
\begin{equation}
  \sigfid^{95}=\frac{\Nexcl}{\mathcal{L}\,\varepsilon\,\etrig}
  \simeq\frac{5.4}{3000\invfb\times0.0733}\simeq0.025\fb .
\label{eq:siglim}
\end{equation}
Because the counts are low the median limit is insensitive to the
functional form of the normalization nuisance---Gaussian and log-normal
treatments agree to the quoted precision---and the exact Poisson
construction is used in place of the asymptotic approximation throughout.
Comparing with the reference normalization $\sigfid=0.604\fb$ gives a signal-strength
limit $\mu_{95}\simeq0.041$ at the \textsc{Delphes} baseline: the benchmark
is excluded at roughly twenty-five times the median sensitivity with a flat
efficiency, rising to ${\sim}30\times$ once the factorized displaced-lepton
efficiency and the mixed $e\mu+\mu\mu$ topology are included and remaining
above ${\sim}14\times$ in the pessimistic efficiency scenario
(Table~\ref{tab:trackeff}). Crucially, this conclusion does
not rely on a precise background. Table~\ref{tab:bkgscen} scans the assumed
residual yield and its uncertainty across four scenarios, from a
background-free detector to a very conservative $B=100$ with a $100\%$
normalization uncertainty; the median exclusion is $44$, $25$, $13$, and
$3$ times the benchmark cross section, respectively. The median limit is
essentially insensitive to a $50\%$ uncertainty on $B$ and stays above
the ten-fold level for any $B\lesssim10$ even with a $100\%$ uncertainty
(Fig.~\ref{fig:reachB}); a mirror-control-region (on/off) treatment that
folds in the control-region statistics gives the same median reach to within
${\simeq}11\%$, including the measured signal contamination of the control
region (Appendix~\ref{app:ddbkg}). The
headroom is set by the displaced-vertex radius, the mass window, and the
timing, not by lepton flavor alone, because the flavor requirement only
removes same-vertex fakes whereas $\RSV$, $\mDV$, and $\dT$ remove the
jet-embedded combinatorics that dominate at $200$ pileup.

All results are offline fiducial sensitivities at $\etrig=1$. Since $\Nexcl$
depends only on the residual background, every exclusion factor scales
exactly linearly with the trigger efficiency,
\begin{equation}
  \frac{\sigfid}{\sigfid^{95}}(\etrig)
  =\etrig\times\Bigl(\frac{\sigfid}{\sigfid^{95}}\Bigr)_{\rm offline},
\label{eq:trigscale}
\end{equation}
with $B$ held fixed (conservative, since a trigger can only remove
background). Table~\ref{tab:trig} gives the minimal $\etrig$ for a
$95\%$~CL and for a tenfold exclusion of the benchmark: in the nominal
scenario it remains excluded for $\etrig\gtrsim0.03$ ($0.06$) at $B=3$ ($10$),
and in the pessimistic one for $\etrig\gtrsim0.07$ ($0.13$). The same scaling
holds across the mass--lifetime scan (Sec.~\ref{sec:reach}).

\begin{table}[t]
\centering
\caption{Benchmark exclusion factor at $\etrig=1$ and $0.5$
[Eq.~(\ref{eq:trigscale})], and the minimal event-level trigger efficiency
for a $95\%$~CL ($1\times$) and a tenfold ($10\times$) exclusion, for the
efficiency scenarios of Table~\ref{tab:trackeff} (--: not reached for
$\etrig\le1$).}
\label{tab:trig}
\begin{adjustbox}{max width=\columnwidth}
\begin{tabular}{lccccc}
\toprule
scenario & $B$ & $\etrig=1$ & $\etrig=0.5$ &
$\etrig^{\min}(1\times)$ & $\etrig^{\min}(10\times)$ \\
\midrule
\textsc{Delphes} baseline & $3$  & $25\times$  & $12.3\times$ & $0.041$ & $0.41$ \\
                          & $10$ & $13\times$  & $6.7\times$  & $0.075$ & $0.75$ \\
nominal                   & $3$  & $30\times$  & $15.2\times$ & $0.033$ & $0.33$ \\
                          & $10$ & $16\times$  & $8.2\times$  & $0.061$ & $0.61$ \\
pessimistic               & $3$  & $14\times$  & $7.2\times$  & $0.070$ & $0.70$ \\
                          & $10$ & $7.8\times$ & $3.9\times$  & $0.129$ & -- \\
\bottomrule
\end{tabular}
\end{adjustbox}
\end{table}

\begin{table}[t]
\centering
\caption{Background scenarios and the resulting median $95\%$~CL$_s$
exclusion at the $m_{\etapm}=300\GeV$ benchmark (\textsc{Delphes}-baseline
$S\simeq133$; the nominal factorized-efficiency plus mixed-topology
treatment rescales every exclusion by ${\simeq}1.24$,
Table~\ref{tab:trackeff}). $B$ is the
assumed residual signal-region background and $\delta B/B$ its relative
uncertainty, folded in as a log-normal nuisance (the median is unchanged
under a Gaussian treatment at these low counts); $\Nexcl$ is the limit on
the signal yield, $\sigfid^{95}$ the corresponding fiducial cross-section
limit, and the last column the exclusion factor
$\sigfid/\sigfid^{95}$.}
\label{tab:bkgscen}
\begin{tabular}{lccccc}
\toprule
scenario & $B$ & $\delta B/B$ & $\Nexcl$ & $\sigfid^{95}$ [fb] & excl. \\
\midrule
optimistic        & 0   & 0\%   & 3.00  & 0.014 & $44\times$ \\
nominal           & 3   & 50\%  & 5.40  & 0.025 & $25\times$ \\
conservative      & 10  & 100\% & 9.97  & 0.045 & $13\times$ \\
very conservative & 100 & 100\% & 38.7  & 0.176 & $3\times$ \\
\bottomrule
\end{tabular}
\end{table}

\section{Projected exclusion reach}
\label{sec:reach}
The benchmark above is a single point in the
mass--lifetime plane. The reach is mapped with a two-dimensional scan
over $m_{\etapm}\in[200,600]\GeV$ and $c\tau(\Ftwo)\in[2,2000]\mm$,
holding $\Deta=1\GeV$ and $\dtwoone=15\GeV$ fixed so that the working
point---the displaced $e\mu$ mass window, the displaced-lepton hardness,
and the flavor branching ratios---transfers unchanged across masses; only
the production cross section and the boost change. The lifetime axis is
obtained by varying the particle-data $\tau_0$ of $\Ftwo$ (Sec.~\ref{sec:sim})
at fixed production, while
each mass requires one new generation. At every grid point the signal
cross section and efficiency are evaluated exactly as for the benchmark,
and the expected $95\%$~CL$_s$ limit and its $\pm1\sigma$/$\pm2\sigma$
bands are computed for the same data-driven background $B\simeq3$. Like all
results here, the scan is an offline fiducial reach: since
$\mu_{95}\propto1/\etrig$ at every grid point, the contour for a trigger
efficiency $\etrig$ is the $\mu_{95}=\etrig$ contour of the scan; for
$\etrig=0.5$, $0.25$, and $0.1$ the nominal mass reach decreases by
${\simeq}20$, $45$, and $80\GeV$ at the lifetime optimum and by ${\simeq}40$,
$80$, and $130$--$150\GeV$ at $c\tau=2$ and $1000\mm$.

We present this reach as a \emph{simplified-model} result: $c\tau(\Ftwo)$
is scanned as a phenomenological free parameter, independently of the
charged-scalar mass. This is well motivated within the DLS, because the
lifetime and the visible signature are governed by different combinations
of the small $F_1$-column Yukawa couplings. At fixed $(Y_\eta)_{\mu F_2}$ the
width scales with the square of their overall size [Eq.~(\ref{eq:amp})], so
$c\tau$ is set by the coupling \emph{scale}; the visible flavor branchings
$\mathrm{Br}(\Ftwo\to e\mu)$ and $\mathrm{Br}(\Ftwo\to\mu\mu)$ are instead
fixed by the coupling \emph{ratio} $(Y_\eta)_{eF_1}/(Y_\eta)_{\mu F_1}$.
Rescaling the $F_1$-column to move $c\tau$ across the grid therefore leaves
the working point---the displaced $e\mu$ mass window and the flavor
branchings---unchanged, which is exactly what lets a single working point
transfer along the lifetime axis; over the scanned range the required
$F_1$-column scale lies between ${\simeq}0.2$ and ${\simeq}6$ times its
benchmark value, below $2\times10^{-3}$, and stays perturbative.
The light-neutrino masses depend on $Y_\eta$ as well, but a rescaling of the
$F_1$ column can be compensated in the oscillation fit by the collider-blind
parameters---the overall scale $m_\nu\propto v_\Xi\sin2\theta_D$ and the
$Y_\eta$ entries that do not enter the displaced signature---without changing
the collider observables (Appendix~\ref{app:consistency}), while the
dark-matter abundance is fixed by dark-sector
(co)annihilation or freeze-in, to which the displaced signature is
insensitive. Each $(m_{\etapm},c\tau)$ point can thus be realized by a
consistent full-model choice without changing the collider observables;
a global mapping of the reach onto the complete DLS parameter space,
including the flavor and dark-matter constraints, is left to a dedicated
study.

\begin{figure}[t]
\centering
\includegraphics[width=0.9\columnwidth]{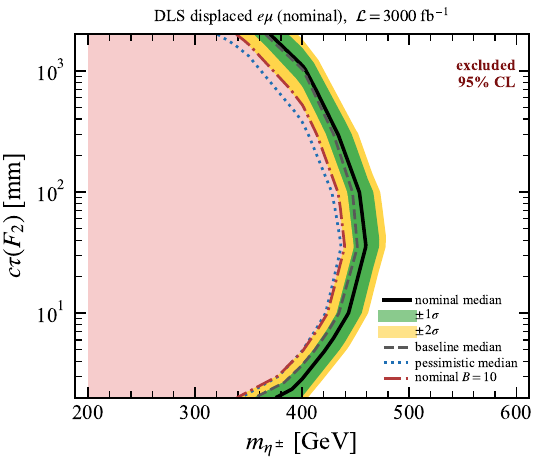}
\caption{Projected median $95\%$~CL$_s$ exclusion in the mass--lifetime
plane at $3000\invfb$ for the data-driven background $B\simeq3$, with
$c\tau(\Ftwo)$ scanned as a phenomenological free parameter
(simplified-model scan; see text). The black curve is the nominal median
expected limit ($\mu_{95}=1$; factorized displaced-lepton efficiency and
mixed $e\mu+\mu\mu$ topology), with green and yellow $\pm1\sigma$ and
$\pm2\sigma$ bands and the shaded region excluded. The dashed and dotted
curves are the medians for the flat-efficiency \textsc{Delphes} baseline and
the pessimistic efficiency scenario; the dash-dotted curve is the nominal
median for a larger background, $B=10$ with a $100\%$ normalization
uncertainty. All curves are offline fiducial reaches at $\etrig=1$.}
\label{fig:reach}
\end{figure}

The resulting median exclusion (Fig.~\ref{fig:reach}) is a tilted island
rather than a rectangle, shaped by two competing effects: the Drell--Yan
cross section falls steeply with $m_{\etapm}$, setting the upper mass
edge, while at fixed $c\tau$ a shorter lifetime drives the decay inside
the $\RSV>5\mm$ requirement and the fiducial $L_{xy}>1\mm$ cut, and a
longer one lets $\Ftwo$ escape the tracking volume, so the efficiency
peaks near $c\tau\sim50\mm$. At this optimum the HL-LHC excludes
charged-scalar masses up to $m_{\etapm}\simeq450\GeV$, the reach
contracting to ${\simeq}350$--$400\GeV$ at the short- and long-lifetime
ends of the scan. The benchmark $m_{\etapm}=300\GeV$ lies well inside the
excluded region across the entire lifetime range, excluded at
$\mu_{95}\simeq0.04$---$\sim\!25\times$ the median sensitivity for the
flat-efficiency baseline and $\sim\!30\times$ once the factorized
displaced-lepton efficiency and the mixed $e\mu+\mu\mu$ topology are
included. The projection is robust against the two leading systematics: the
flat-efficiency baseline, the pessimistic-efficiency, and the $B=10$
medians (Fig.~\ref{fig:reach}) all lie close to the nominal band, so the
excluded island barely contracts either under the efficiency modeling or
when the background is raised from $B=3$ to $B=10$.

\section{Low-energy CLFV}
The same Yukawa couplings drive the radiative decay $\mu\to e\gamma$.
Because the neutral dark scalars couple to neutrinos rather than charged
leptons, the only charged state circulating in the loop is $\etapm$, and
the rate is the standard inert-scalar
dipole~\cite{Ma:2006km,Calibbi:2017uvl},
\begin{equation}
  \mathrm{Br}(\mu\to e\gamma)=
  \frac{3\alpha_{\rm em}}{64\pi G_F^2 m_{\etapm}^4}
  \Bigl|\sum_{k}(y_\eta)_{ek}\,(y_\eta)^{*}_{\mu k}\,
        F_2\!\left(\tfrac{M_{F_k}^2}{m_{\etapm}^2}\right)\Bigr|^2,
\label{eq:meg}
\end{equation}
with $(y_\eta)_{ik}=(Y_\eta)_{ik}/\sqrt2$ the physical vertex coupling
and $F_2(x)=(1-6x+3x^2+2x^3-6x^2\ln x)/[6(1-x)^4]$. Both vertices are
left-handed, so the chirality flip is supplied by the external muon mass
and there is no $M_{F}/m_\mu$ enhancement. The sum is dominated by the
$\Ftwo$ loop, $(Y_\eta)_{eF_2}(Y_\eta)_{\mu F_2}=5\times10^{-5}$ with
$F_2(M_{\Ftwo}^2/m_{\etapm}^2)\simeq0.084$, giving
\begin{equation}
  \mathrm{Br}(\mu\to e\gamma)\simeq4.3\times10^{-16},
\label{eq:megnum}
\end{equation}
a factor of $\sim\!350$ below the current MEG~II limit
$1.5\times10^{-13}$~\cite{MEGII:2025xpg}. The trilepton mode $\mu\to3e$
and $\mu$--$e$ conversion receive, beyond this dipole, non-dipole
photon- and $Z$-penguin and box contributions, which in scotogenic-type
models need not be subdominant and can even exceed
$\mu\to e\gamma$~\cite{Toma:2013zza,Vicente:2014wga}. Two features of the
present benchmark keep them under control. The box amplitudes carry two
additional $e$-column insertions, all $\le\mathcal{O}(10^{-4})$, which
suppress them by $\sim|(y_\eta)_{eF}|^2/(e^2F_2)\sim10^{-5}$ relative to
the dipole; and the $Z$-penguin enhancement that can lift $\mu\to3e$
above $\mu\to e\gamma$ requires $M_{F}\gg m_{\etapm}$, whereas the
compressed spectrum here has $M_{F}^2/m_{\etapm}^2\simeq1$, leaving the
penguin loop functions comparable to the dipole. The dipole therefore
dominates, and the standard $\alpha$-suppressed
relation~\cite{Calibbi:2017uvl} gives
$\mathrm{Br}(\mu\to3e)\simeq3\times10^{-18}$ with a comparable $\mu$--$e$
conversion rate, both far below the reach of Mu3e~\cite{Mu3e:2020gyw} and
Mu2e/COMET~\cite{Mu2e:2014fns,COMET:2018auw,SINDRUMII:2006dvw}. The three
observables, together with their current limits and projected sensitivities,
are collected in Table~\ref{tab:clfv}.

That the displaced search is the more sensitive probe is structural, not
accidental. The radiative rate scales with the \emph{product}
$(Y_\eta)_{eF_2}(Y_\eta)_{\mu F_2}$ and is throttled by the small
$e$-column coupling, whereas the prompt $\etapm\to\mu\Ftwo$ branching and
the displaced $\Ftwo$ decay are governed \emph{separately} by
$(Y_\eta)_{\mu F_2}=0.1$ and the small $F_1$-column (production itself
being the Yukawa-independent gauge process). The collider and the muon
experiments therefore constrain
different combinations of $Y_\eta$; for less hierarchical textures the
$\mu\to e\gamma$ bound tightens and the two become directly
complementary.

\section{Conclusions}
The dark linear seesaw predicts a displaced collider signature that no SM
process reproduces: a same-vertex $e^{\pm}\mu^{\mp}$ pair with
a late time of arrival from a slow, massive parent and an invisible $\Fone$. The two
compressed splittings that define the model are not incidental---the same
$\dtwoone$ that fixes the displaced $e\mu$ mass window also sets the
$\Ftwo$ lifetime, and $\Deta$ is what renders the production handle
invisible and forces the analysis onto the displaced vertex.

Quantitatively, at $m_{\etapm}=300\GeV$ and $3000\invfb$ the selection
yields $\simeq133$ signal events at the \textsc{Delphes} baseline against a
benchmark residual background of $B\simeq3$ events, giving a projected
$95\%$~CL limit on the fiducial cross section of
$\sigfid^{95}\lesssim0.025\fb$, a factor of $\sim\!25$ below the model
prediction. Including the factorized displaced-lepton
efficiency and the mixed $e\mu+\mu\mu$ topology raises this to ${\sim}30\times$
for $B=3$ and ${\sim}16\times$ for $B=10$ in the nominal scenario, and it
remains above ${\sim}14\times$ in the pessimistic efficiency case for $B=3$;
the exclusion stays above tenfold for any residual background up to ten
events (Table~\ref{tab:bkgscen}). These offline sensitivities scale linearly
with the trigger efficiency (Table~\ref{tab:trig}). The small residual follows from a
kinematic boundary together with the timing: in the simulated samples the
combinatorial fakes that reach a large vertex radius do not also reach a
high vertex mass, so the $10$--$16\GeV$ window with $\RSV>5\mm$ contains no
simulated candidate, and the one-sided late timing further separates the
slow signal from the time-symmetric prompt fakes. The value $B\simeq3$ is a
benchmark for a future data-driven measurement built on the timing mirror
and the mass/radius sidebands, not a counted background.

The low-energy CLFV rates for this spectrum are small---
$\mathrm{Br}(\mu\to e\gamma)\simeq4\times10^{-16}$, more than two orders
of magnitude below the current MEG~II limit and below the projected
muon-CLFV sensitivities---so the benchmark is a collider-only target, and
the displaced search and the muon program constrain complementary
combinations of $Y_\eta$. A scan of the mass--lifetime plane extends the
exclusion to charged-scalar masses of $\simeq450\GeV$ at the lifetime
optimum. The leading reconstruction systematic, the $L_{xy}$-dependent
displaced-track efficiency that the fast simulation models in
$(p_T,\eta)$ only, is bounded by an explicit per-lepton efficiency scan
(Fig.~\ref{fig:trackeff}): the exclusion stays above tenfold for a
per-lepton efficiency $\varepsilon_\ell\gtrsim0.65$.

\medskip
\noindent\textbf{Acknowledgement.}\quad
The author thanks colleagues at the Institute of High Energy
Physics for stimulating discussions.
This work is supported by the Internal Research Fund of the
Institute of High Energy Physics, Chinese Academy of Sciences.


\medskip
\appendix
\makeatletter
\renewcommand\@seccntformat[1]{\appendixname~\csname the#1\endcsname:\hskip\betweenumberspace}
\makeatother
\noindent
These appendices collect the technical input underlying the main-text
results: the comparison with existing displaced searches and the recast of
the most sensitive of them, the trigger and displaced-track efficiency
model, the decay-width and lifetime relations that place $\Ftwo$ in the
displaced regime, the data-driven background method and the timing
observable on which it rests, the background sample composition, the
low-energy CLFV predictions, and the consistency of the benchmark with
neutrino, dark-matter, electroweak, and theoretical constraints.

\section{Comparison with and recast of existing displaced searches}
Table~\ref{tab:searches} surveys the displaced-lepton and
displaced-vertex searches relevant to the DLS $e\mu$ signature and
identifies, for each, the feature that places the benchmark outside its
sensitivity.

\begin{table*}[t]
\centering
\caption{Representative displaced-lepton and displaced-vertex searches
relevant to the DLS $e\mu$ signature, and the feature that places the
benchmark outside their sensitivity. None combines a low-mass $e\mu$
vertex with precision timing in the soft, compressed regime.}
\label{tab:searches}
\begin{tabular}{lcl}
\toprule
search & common $e\mu$ vertex & feature evaded by benchmark \\
\midrule
ATLAS~\cite{ATLAS:2019tkk}            & yes & $m_{\ell\ell}\gtrsim12\GeV$; prompt trigger; no timing \\
ATLAS~\cite{ATLAS:2026OSDileptonDV}   & one & soft, low-$\mDV$ regime; no timing \\
CMS~\cite{CMS:2014hka}                & yes & prompt high-$p_T$ leptons; no timing \\
ATLAS~\cite{ATLAS:2021DisplacedLeptons,ATLAS:2024tnm} & no & no common $e\mu$ vertex; no timing \\
\bottomrule
\end{tabular}
\end{table*}

The most sensitive existing probe is the ATLAS opposite-sign
displaced-dilepton search~\cite{ATLAS:2026OSDileptonDV}. Applying its
selection to the benchmark signal vertices gives the cutflow of
Table~\ref{tab:atlasrecast}: the fiducial and displacement requirements
are easily met, but the $m_{\rm DV}>12\GeV$ requirement---the benchmark
mass peaks at $9\GeV$---and especially the hard single-lepton trigger
($\mu$ with $p_T>60\GeV$ or $e$ with $p_T>140\GeV$, whereas the displaced
leptons here have $p_T\lesssim35\GeV$) reduce the predicted signal-region
yield to $\simeq2\times10^{-3}$ events at $140\fb^{-1}$, far below the
background-free limit $S_{95}\simeq3$. Even with the trigger removed, the
offline acceptance yields only $\simeq1$ event, so the benchmark would
evade this search regardless of the trigger.

\begin{table}[t]
\centering
\caption{Recast of the ATLAS opposite-sign displaced-dilepton
search~\cite{ATLAS:2026OSDileptonDV} onto the DLS benchmark: cumulative
acceptance$\times$efficiency $A\varepsilon$ of the benchmark $e\mu$
vertices under the ATLAS selection, and the predicted ATLAS signal-region
yield $N=\sigfid\,\mathcal{L}\,A\varepsilon$ ($\sigfid=0.604\fb$). ATLAS
observe zero events in a background-free analysis, giving a $95\%$ CL limit
$S_{95}\simeq3$. The benchmark yield lies far below this limit; the hard
single-lepton trigger is the dominant factor, but even the trigger-free
offline acceptance does not reach the limit.}
\label{tab:atlasrecast}
\begin{adjustbox}{max width=\columnwidth}
\begin{tabular}{lccc}
\toprule
ATLAS selection & $n_{\rm vtx}$ & $A\varepsilon$ & $N(140\,\text{fb}^{-1})$ \\
\midrule
fiducial $2<R_{xy}<300$ mm & 49496 & $0.247$ & $20.9$ \\
lepton $p_T>10$ GeV, $|\eta|<2.47/2.5$ & 14189 & $0.071$ & $6.0$ \\
$m_{\rm DV}>12$ GeV & 2460 & $0.012$ & $1.0$ \\
ATLAS trigger ($\mu\,p_T{>}60$ or $e\,p_T{>}140$) & 5 & $3\times10^{-5}$ & $0.002$ \\
\midrule
ATLAS $95\%$ CL limit & \multicolumn{2}{c}{--} & $3.0$ \\
\bottomrule
\end{tabular}
\end{adjustbox}
\end{table}

The displaced leptons of the benchmark are produced at large radius---the
signal-region transverse vertex radius has quartiles
$R_{\rm SV}=26/48/79\mm$ (25/50/75\%)---where the large-radius-tracking
efficiency, not modeled by the prompt \textsc{Delphes} parametrization, is
the leading reconstruction systematic.

The factorized per-lepton efficiency of Sec.~\ref{sec:selection},
$\varepsilon_{\rm lep}=\varepsilon_0^{\rm flavor}\,f_{d_0}(|d_0|)\,
f_{\rm vtx}(R_{\rm SV})\,f_{p_T}(p_T)\,f_\eta(\eta)$, is anchored to published
displaced-tracking performance rather than to a single flat value, and
describes offline reconstruction only. Its
$|d_0|$ factor follows the ATLAS large-radius-tracking (LRT) measurement,
which stays efficient out to $|d_0|\simeq300\mm$ with a muon reconstruction
efficiency that falls from ${\simeq}0.90$ at small impact parameter to
${\simeq}0.60$ near the top of that range~\cite{ATLAS:2021DisplacedLeptons};
averaged over the benchmark signal-region $|d_0|$ distribution this gives
$\langle\varepsilon_\mu\rangle\simeq0.85$. The displaced-electron leg, which
must additionally match a large-radius track to an ECAL cluster, is taken at
$\varepsilon_0^{e}\simeq0.78\,\varepsilon_0^{\mu}$, consistent with CMS
displaced-lepton performance~\cite{CMS:2021kdm,Alimena:2019zri}. The remaining
$f_{\rm vtx}$, $f_{p_T}$, and $f_\eta$ are mild $\mathcal{O}(1)$ modulations
over the signal-region range, so the $e\mu$-vertex weight
$w=\varepsilon_e\varepsilon_\mu$ has a nominal mean
$\langle w\rangle\simeq0.52$---equivalently $\varepsilon_\ell\simeq0.72$ on the
flat-efficiency curve below. The \emph{nominal} scenario is tuned to this
Run-3 LRT performance; the \emph{pessimistic} scenario applies a
downward variation to $\langle w\rangle\simeq0.25$, bracketing the residual
uncertainty in displaced $e/\mu$ reconstruction at $\langle\mu\rangle=200$
pileup.

\begin{figure}[t]
\centering
\includegraphics[width=0.9\columnwidth]{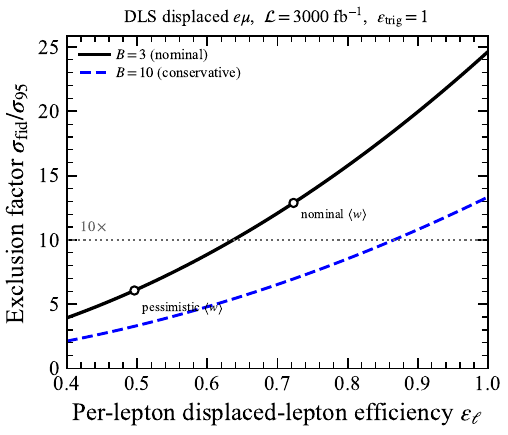}
\caption{Benchmark exclusion factor $\sigfid/\sigfid^{95}$ versus a flat
per-displaced-lepton efficiency $\varepsilon_\ell$ for the both-$e\mu$
topology, for the nominal ($B=3$, solid) and conservative ($B=10$, dashed)
backgrounds; markers denote the nominal and pessimistic mean weights of
Table~\ref{tab:trackeff}, $\varepsilon_\ell=\langle w\rangle^{1/2}$, and the dotted
line is the tenfold level. This flat-efficiency, both-$e\mu$ scan is a
conservative cross-check; the factorized efficiency and the mixed
$e\mu+\mu\mu$ topology (Table~\ref{tab:trackeff}) raise the nominal
exclusion further.}
\label{fig:trackeff}
\end{figure}

Figure~\ref{fig:trackeff} shows, for
the both-$e\mu$ topology alone, the benchmark exclusion as a function of a
flat per-lepton efficiency $\varepsilon_\ell$---a conservative cross-check
that the exclusion stays above tenfold for $\varepsilon_\ell\gtrsim0.65$ even
before the factorized efficiency and mixed topology of
Table~\ref{tab:trackeff} are included (the nominal and pessimistic mean
weights $\langle w\rangle\simeq0.52$ and $0.25$ correspond to
$\varepsilon_\ell\simeq0.72$ and $0.50$ on this curve). Two detector inputs
are sub-leading by comparison: the timing detector assigns a valid time to
$\ge1$ vertex track in $90\%$ of clustered vertices (already folded into
$\varepsilon$) and to $\ge2$ in $67\%$, so requiring two timed tracks for a
more robust median time would cost a further $\sim\!25\%$; and degrading
the timing resolution from $30$ to $60\ps$ reduces the timed-vertex count
by $17\%$. The selection is insensitive to the displaced-lepton impact-parameter
requirement, the signal-region yield varying by $\lesssim1\%$ over
$d_0^{\min}=1$--$5\mm$.

\section{Decay width and lifetime}
\label{app:width}
The displaced decay $\Ftwo\to\ell_a\ell_b\Fone$ proceeds through an
off-shell $\etapm$ [Eq.~(\ref{eq:amp})]. Summed over the open three-body
channels, the total width follows the off-shell scaling
$\Gamma(\Ftwo)\propto|(Y_\eta)_{\mu F_2}(Y_\eta)_{\ell F_1}|^2\,\dtwoone^5/m_{\etapm}^4$, fixed by the small
$F_1$-column couplings and the energy release $\dtwoone=15\GeV$; the full
phase-space expression is that of Ref.~\cite{CarcamoHernandez:2023eko}. The
neutral-current mode $\Ftwo\to\Fone\nu\bar\nu$ proceeds through the same
Yukawa structure with off-shell neutral scalars $(D_i,A_i)$ in place of
$\etapm$. Evaluated with \textsc{MadWidth}~\cite{Alwall:2014hca} over the full
three-body phase space at the benchmark
($\theta_D=0.01$, $m_{D_1}=m_{A_1}=350\GeV$, $m_{D_2}=400\GeV$,
$m_{A_2}=420\GeV$), it totals $\mathrm{Br}=1.2\%$, dominated by the
lepton-number-conserving $\nu\bar\nu$ channels ($1.16\%$); the
lepton-number-violating $\nu\nu$ channels ($0.06\%$) are suppressed by the
$CP$-even/$CP$-odd near-degeneracy in the same way as the light-neutrino mass.
The invisible mode is thus negligible for the signal and is included in the
total width used for $\mathrm{Br}(\Ftwo\to e\mu)$ and $c\tau$. For the
benchmark couplings the total width gives a proper decay length
$c\tau(\Ftwo)=68.8\mm$, well inside the tracking volume. The charged
scalar instead decays promptly through the two-body mode
$\etapm\to\ell\Ftwo$, with $c\tau(\etapm)\sim0.1\,\mathrm{nm}$, so the
only macroscopic displacement in the event is that of $\Ftwo$. Since the
production cross section and kinematics are independent of $c\tau$, the
lifetime is scanned by varying the particle-data lifetime $\tau_0$ at
fixed matrix-element generation.

\section{Data-driven background estimate}
\label{app:ddbkg}
The signal-region yield is predicted from the timing mirror,
$N_{\rm SR}=\kappa\,N_{\rm mirror}$, where $N_{\rm mirror}$ counts
candidates in the kinematically identical early-time region
$\dT_{\rm med}<-90\ps$.

A mirror region defined by $\dT_{\rm med}<-90\ps$ alone is not perfectly
signal-free. Measured on the simulated signal under the full signal-region
kinematics, its contamination $f\equiv N_{\rm CR}/N_{\rm SR}$ is $\simeq\!10\%$
at the benchmark; along $m_{\etapm}=300\GeV$ it ranges from
$\simeq\!5$--$9\%$ at long lifetime to $\simeq\!11$--$16\%$ near the sensitivity
peak ($c\tau\sim35$--$50\mm$) and up to $\simeq\!46\%$ at the shortest lifetime
($c\tau=2\mm$), ${\simeq}15\%$ aggregated over the grid. This leakage is
\emph{not} genuine early arrival: the leaking vertices have a deep-negative
median delay ($\langle\dT_{\rm med}\rangle\simeq-210\ps$), and almost none of
their timed tracks is individually delayed by more than $3\sigma_t$---the
signature of a mis-associated primary vertex at $\langle\mu\rangle=200$
rather than of a slow parent. Since the same mechanism fills the mirror region
with background, the leak cannot be removed by a timing requirement on the
vertex without removing that background as well: requiring most of the timed
tracks of the vertex to be individually late, for instance, is essentially
equivalent to the signal-region condition $\dT_{\rm med}>+3\sigma_t$ and
would empty the control region. The contamination is therefore carried as a
signal term $fS$ in the control region of the on/off likelihood; at the
benchmark it weakens the on/off median limit by $5\%$ ($B=3$) to $11\%$
($B=10$), while the signal-region selection, the cut flow, and all yields are
unaffected. Up to this measured signal term, the mirror region isolates the
time-symmetric prompt fakes---heavy-flavor $e\mu$ vertices and instrumental
fakes---whose mismeasured or wrong-vertex times are equally likely to fall
early or late. The transfer factor $\kappa$ is measured in a
prompt control sample
(low-$\RSV$ vertices or $Z\to\ell\ell$). It is not assumed symmetric:
displaced fakes acquire a late bias from the upstream primary-vertex time
reference, so that $\kappa$ grows from $\simeq\!1.0$ at $\RSV\sim3$--$5\mm$
to $\simeq\!1.5$--$2$ beyond $15\mm$, and is applied as a function of
$\RSV$. A same-sign $e^{\pm}\mu^{\pm}$ selection and an ABCD
construction in $(\mDV,\dT)$ provide orthogonal estimates of the
charge-symmetric and combinatorial components. In the simulated samples
no candidate survives $\RSV>5\mm$ inside the $10$--$16\GeV$ window
(Table~\ref{tab:bkg}); extrapolating the steeply falling displaced-fake
mass spectrum into the window gives $B\simeq3$ events, and the resulting
exclusion is stable across $B\in[0,36]$.

\section{Timing observable}
\begin{figure}[h!]
\centering
\includegraphics[width=0.9\columnwidth]{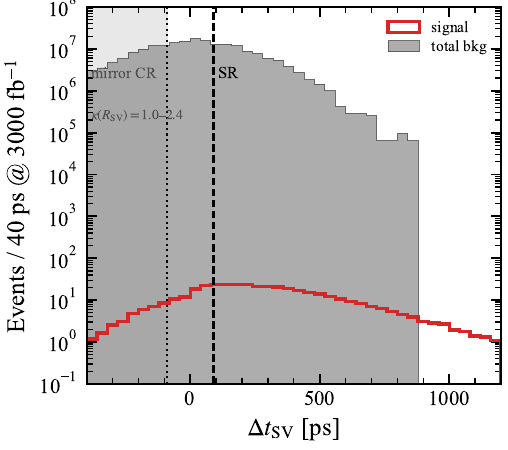}
\caption{Median time delay $\Delta t_{\rm SV}$ of the displaced leptons
for signal and the total simulated background at preselection (before the
$\RSV>5\mm$ requirement), weighted to $3000\invfb$. The slow $\Ftwo$
shifts the signal to positive delays, peaking well inside the signal
region $\dT_{\rm med}>+90\ps$ (dashed); the kinematically identical mirror
control region $\dT_{\rm med}<-90\ps$ (dotted) contains genuine signal only
through mis-associated primary-vertex times (${\simeq}10\%$ of the
signal-region yield at the benchmark, carried in the likelihood;
Appendix~\ref{app:ddbkg}) and sets
the data-driven background prediction. In this timing projection the
heavy-flavor background still overlaps the signal region by many orders of
magnitude; it is the displaced-vertex-radius requirement $\RSV>5\mm$ that
removes it, with the timing mirror then fixing the residual estimate.}
\label{fig:dt}
\end{figure}

The discriminating delay $\dT_{\rm med}$ is the median arrival time of the
displaced leptons relative to a prompt, $\beta=1$ particle from the same
primary vertex, reconstructed from timing-detector hits with a per-hit
resolution $\sigma_t=30\ps$~\cite{CMS:2667167,ATLAS:HGTD_TDR}. A slow
$\Ftwo$ of velocity $\beta<1$ travelling a length $L$ before decaying
delays its daughters by $\Delta t=(L/c)(1/\beta-1)$, which grows with both
the slowness and the flight length of the parent; for the benchmark
spectrum this places $69\%$ of decays beyond the $+90\ps=3\sigma_t$
threshold (Table~\ref{tab:cutflow}), whereas prompt backgrounds peak at
$\dT\simeq0$ (Fig.~\ref{fig:dt}). The same construction with the opposite
sign defines the mirror control region used above.

\begin{table}[h]
\centering
\caption{Simulated SM background samples at $\sqrt{s}=14\TeV$. For each
process we list the cross section, the number of generated events, the
equivalent integrated luminosity $\mathcal{L}_{\rm MC}$, the number of
opposite-flavor $e\mu$ displaced-vertex candidates at preselection
($n_{e\mu}$), the maximum reconstructed $\mDV$, the number of
in-window ($10<\mDV<16\GeV$) combinatorial fake vertices at low
$\RSV<5\mm$, and the survivors after $\RSV>5\mm$. The $b\bar b$ and
$c\bar c$ samples are statistics-limited; all surviving fakes sit at
$\RSV\sim3$--$4\mm$ and are removed by the $\RSV$ requirement, leaving
no simulated candidate in the signal region.}
\label{tab:bkg}
\setlength{\tabcolsep}{3.5pt}
\begin{adjustbox}{max width=\columnwidth}
\begin{tabular}{lcccccc}
\toprule
Process & $\sigma$ & $N_{\rm gen}$ & $\mathcal{L}_{\rm MC}$ &
 $n_{e\mu}$ & fakes & SR/CR \\
 & (pb) & & (fb$^{-1}$) & & ($\RSV{<}5$) & ($\RSV{>}5$) \\
\midrule
$b\bar b$            & $3.1{\times}10^{6}$ & $3.0{\times}10^{8}$ & $0.094$ & $7241$ & $2$ & $0$ \\
$c\bar c$            & $2.1{\times}10^{6}$ & $1.0{\times}10^{9}$ & $0.47$  & $131$  & $0$ & $0$ \\
$t\bar t$            & $598$               & $3.0{\times}10^{7}$ & $50.2$  & $1266$ & $0$ & $0$ \\
$tW$                 & $66$                & $5.0{\times}10^{7}$ & $763$   & $1487$ & $1$ & $0$ \\
single top ($t$)     & $204$               & $1.0{\times}10^{8}$ & $488$   & $3287$ & $1$ & $0$ \\
\bottomrule
\end{tabular}
\end{adjustbox}
\end{table}

\section{Low-energy CLFV predictions}
The benchmark spectrum and Yukawa texture of the main text
($m_{\etapm}=300\GeV$, $(Y_\eta)_{eF_2}(Y_\eta)_{\mu F_2}=5\times10^{-5}$) fix
the low-energy charged-lepton-flavor-violating (CLFV) muon rates collected in
Table~\ref{tab:clfv}. These rates depend only on the charged-scalar
($\etapm$) loop and are independent of the small neutral mixing angle
$\theta_D$, so no value of $\theta_D$ enters. The radiative decay
$\mu\to e\gamma$ is the inert-scalar dipole of Eq.~(\ref{eq:meg}). For
$\mu\to3e$ and $\mu$--$e$ conversion the non-dipole photon-/$Z$-penguin and
box contributions~\cite{Toma:2013zza,Vicente:2014wga} are suppressed here---the
box by the small $e$-column couplings and the $Z$-penguin by the compressed
spectrum $M_F^2/m_{\etapm}^2\simeq1$---so the dipole-dominated,
$\alpha$-suppressed estimates apply. All three predictions lie well below both
the current limits and the projected next-generation sensitivities, confirming
that this benchmark is a collider-only target.

\begin{table}[h]
\centering
\caption{Predicted low-energy CLFV muon observables for the benchmark
spectrum, with the current $90\%$~CL limits and the projected next-generation
sensitivities; see text for the dipole/penguin/box treatment and the
$\theta_D$-independence.}
\label{tab:clfv}
\setlength{\tabcolsep}{4pt}
\begin{tabular}{lccc}
\toprule
Observable & Prediction & Current limit & Future \\
           & (this work)& (90\% CL)     & sensitivity \\
\midrule
$\mathrm{Br}(\mu\to e\gamma)$ & $4.3{\times}10^{-16}$
   & $1.5{\times}10^{-13}$\,\cite{MEGII:2025xpg}
   & $6{\times}10^{-14}$ \\
$\mathrm{Br}(\mu\to3e)$       & ${\sim}3{\times}10^{-18}$
   & $1.0{\times}10^{-12}$\,\cite{Bellgardt:1987du}
   & $10^{-15}$--$10^{-16}$\,\cite{Mu3e:2020gyw} \\
$R_{\mu e}(\mu N{\to}eN)$     & ${\sim}10^{-18}$
   & $7{\times}10^{-13}$\,\cite{SINDRUMII:2006dvw}
   & $6{\times}10^{-17}$\,\cite{Mu2e:2014fns,COMET:2018auw} \\
\bottomrule
\end{tabular}
\end{table}

\section{Benchmark consistency}
\label{app:consistency}
The $m_{\etapm}=300\GeV$ point is a collider benchmark, but it must remain
compatible with neutrino, dark-matter, electroweak, and theoretical
constraints; Table~\ref{tab:consistency} summarizes how each is
accommodated. The light-neutrino masses and mixing are reproduced by the
linear-seesaw relation $m_\nu\propto v_\Xi\sin2\theta_D$ together with the
$F$-column Yukawa structure of Ref.~\cite{CarcamoHernandez:2023eko}; the
couplings fixed by the collider observables---the production entry
$(Y_\eta)_{\mu F_2}=0.1$ and the $F_1$-column couplings that set the
displaced decay---are only a subset of the full neutrino fit, so the
oscillation data and the collider signature constrain largely independent
combinations of parameters, and the global-fit values of
$(\Delta m^2_{21},\Delta m^2_{31},\sin^2\theta_{12},\sin^2\theta_{23},
\sin^2\theta_{13})$ are accommodated by adjusting the remaining,
collider-blind parameters---the overall scale $v_\Xi\sin2\theta_D$ and the
$Y_\eta$ entries that do not enter the displaced signature---also when the
$F_1$ column is rescaled across the lifetime grid of Sec.~\ref{sec:reach}. The lepton-number-violating triplet vacuum
expectation value $v_\Xi\simeq2\GeV$ sits below the $\rho$-parameter bound
($\lesssim4\GeV$). The lightest $\mathbb{Z}_2$-odd state, $\Fone$ at
$284\GeV$, is collider-stable and supplies the missing momentum; whether it
is all, part, or none of the cosmological dark matter is fixed by the
dark-sector (co)annihilation and freeze-in dynamics rather than by the
collider observables, so the signature studied here is insensitive to that
choice. (The default FIMP option of the reference implementation is a
distinct cosmological benchmark and is not used for the collider study.)
The neutral dark scalars at $350$--$420\GeV$ keep the custodial-breaking
mass splittings small, consistent with the electroweak $S$ and $T$
parameters, and all Yukawa couplings $\le0.1$ and scalar quartics of
$\mathcal{O}(1)$ lie within the perturbativity and vacuum-stability bounds.

\begin{table*}[h]
\centering
\caption{Consistency of the $m_{\etapm}=300\GeV$ benchmark with
non-collider constraints. ``By construction'' denotes quantities arranged
through the model's free parameters (the neutrino fit and the dark-sector
couplings) that are not fixed by the collider observables studied here.}
\label{tab:consistency}
\setlength{\tabcolsep}{4pt}
\begin{tabular}{lll}
\toprule
constraint & benchmark input & status \\
\midrule
$\nu$ masses/mixing & $m_\nu\propto v_\Xi\sin2\theta_D$, $F$-column $Y_\eta$ & fit (by construction) \\
$\rho$ parameter    & $v_\Xi\simeq2\GeV<4\GeV$                              & satisfied \\
EW $S,T$            & neutral scalars $350$--$420\GeV$, small splittings    & compatible \\
$\Fone$ dark state  & $m_{\Fone}=284\GeV$, $\mathbb{Z}_2$-stable           & relic set by dark sector \\
perturbativity      & $Y_\eta\le0.1$, quartics $\mathcal{O}(1)$            & within bounds \\
LFV                 & see Table~\ref{tab:clfv}                              & below all limits \\
\bottomrule
\end{tabular}
\end{table*}

\bibliographystyle{elsarticle-num}
\bibliography{references}

\end{document}